\documentclass[11pt]{article}

\usepackage{times}
\usepackage{soul}
\usepackage{url}
\usepackage[utf8]{inputenc}
\usepackage{graphicx}
\usepackage{amsmath}
\usepackage{booktabs}
\usepackage{algorithm}
\usepackage{algorithmic}
\usepackage{mathrsfs}
\usepackage[T1]{fontenc}
\usepackage{verbatim}
\usepackage{color}
\usepackage{stmaryrd}
\usepackage{enumerate}
\usepackage{xspace}
\usepackage{multirow}
\usepackage{adjustbox}
\usepackage{amssymb}
\usepackage[breaklinks]{hyperref}
\usepackage{tikz}
\usepackage{parskip}
\usepackage{cite}
\usepackage{amsthm}

\newtheoremstyle{spacedplain}{\bigskipamount}{\medskipamount}{\itshape}{}{\bfseries}{.}{.5em}{}
\newtheoremstyle{spaceddefinition}{\bigskipamount}{\medskipamount}{\normalfont}{}{\bfseries}{.}{.5em}{}
\theoremstyle{spacedplain}
\newtheorem{theorem}{Theorem}
\newtheorem{lemma}[theorem]{Lemma}

\theoremstyle{spaceddefinition}
\newtheorem{definition}{Definition}

\newtheorem{remark}{Remark}
\makeatletter
\renewenvironment{proof}[1][\proofname]{\par
  \addvspace{\bigskipamount}
  \pushQED{\qed}
  \normalfont \topsep6\p@\@plus6\p@\relax
  \trivlist
  \item[\hskip\labelsep\itshape #1\@addpunct{.}]\ignorespaces
}{\popQED\endtrivlist\@endpefalse}
\makeatother

\usetikzlibrary{decorations,decorations.pathmorphing,arrows,shapes,%
  automata,backgrounds,fit,calc,petri,patterns,matrix}
\usepackage{array}
\newcolumntype{H}{>{\setbox0=\hbox\bgroup}c<{\egroup}@{}}
\usepackage{authblk}
\usepackage{wojtek15logics,wojtek15other}
\newcommand{\Act}{{Act}}

\newcolumntype{d}[1]{D{.}{.}{#1}}
\usepackage{amsthm}
\theoremstyle{plain}
\theoremstyle{remark}

\title{Towards Losless Abstraction for Strategic Abilities in Hierarchical Models}
\author{Emilia Śliwka,$^1$ Wojciech Jamroga,$^{2,3}$ and Damian Kurpiewski$^{2,3}$}
\affil{
  ${}^1$ Warsaw University of Life Sciences \\
  ${}^2$ Institute of Computer Science, Polish Academy of Sciences \\
  ${}^3$ Nicolaus Copernicus University in Toruń
}
\date{}

\begin{document}
\maketitle

\begin{abstract}
Model checking for multi-agent systems using Alternating-time Temporal Logic (ATL) often suffers from state-space explosion, even when using structured models like HCGMs. To reduce the size of the state space, in this report we propose a lossless abstraction method for the leaf modules of HCGMs. We simplify leaf modules by replacing their internal states with direct input to output transitions and a single abstract placeholder state, which preserves the module's behavior. Ultimately, this method maintains the strategic abilities of agents while establishing a mathematical foundation for developing a fully 3-valued, coalition-labeled abstraction.
\end{abstract}

\newpage
\newpage{}

\section{Introduction}
\label{sec:intro}
Multi-agent systems (MAS) consist of autonomous agents operating within a shared environment~\cite{Weiss99mas,Wooldridge02intromas}. Alternating-time Temporal Logic (ATL) is a logic of strategic ability that lets us express statements about agents' outcomes in strategic games, while model checking provides an automated framework for verifying these properties~\cite{Alur02ATL,Schobbens04ATL,Jamroga15specificationMAS}. In combination with ATL, one typically uses Concurrent Game Models (CGMs), where all agents choose actions simultaneously, and these joint actions determine transitions to subsequent states.

A major problem in model checking is the state-space explosion. In this paper, we examine two established approaches to mitigating this issue: hierarchical models and state abstraction, and propose a method that combines them. First, we recall Hierarchical Concurrent Game Models (HCGMs), a hierarchical extension of CGMs introduced by Galimullin et al.~\cite{Galimullin26hierarchical} and inspired by~\cite{Alur99hierarchical,Alur01mcheckHierarchical}. HCGMs simplify the representation of complex systems by isolating specific parts of them into closed "boxes", allowing us to better understand the system's high-level structure and behaviour.

Although hierarchical models offer a more intuitive presentation, there is still a need to reduce the computational complexity of HCGMs. There are currently multiple methods for abstraction of non-hierarchical models, where the core principle is to reduce the overall state space~\cite{Clarke94abstraction,Dams97abstraction,Cohen09abstraction-MAS,Belardinelli11data-abstraction,Dams18abstraction+refinement,Belardinelli23abstractionSL,Jamroga23variableabstraction}. This can be achieved by removing concrete states and replacing them with abstract ones. An example of such abstraction is three-valued variable-based abstraction~\cite{Godefroid02abstraction}, where states that agree on certain variables are merged into a single abstract state, and the transitions from this new state are "may" or "must" transitions.

In this paper, we propose a lossless state abstraction method for the leaf modules of HCGMs. The general abstraction scheme that can be applied to any module in the hierarchy is left for future work.

\section{Preliminaries}
\label{sec:preliminaries}
In this section, we recall the standard definitions of Alternating-Time Temporal Logic and Concurrent Game Models~\cite{Alur02ATL,Schobbens04ATL,Jamroga15specificationMAS}. Throughout the report, we assume perfect information and memoryless strategies.

\subsection{Concurrent Game Models}\label{sec:cgm}
A \textbf{Concurrent Game Model (CGM)} is a structure that represents a game in which players (or agents) act simultaneously, and the transition to a successor state is defined by the current state and a combination of all players' actions.

\begin{definition}[\CGM]\label{def:cgm}
A $\CGM$ is a tuple $M = (\Agt, St, \Act, d, \tau, \V)$, where:
\begin{itemize}
    \item $\Agt = \{a_1, \dots, a_n\}$ is a finite nonempty set of agents.
    \item $St = \{q_1,...,q_m\}$ is a finite nonempty set of states.
    \item $\Act$ is a nonempty set of atomic actions. We denote a set of joint actions (individual actions played synchronously by all agents) as $ACT = \ Act^ {|\Agt |}$.
    \item $d: \Agt \times St \to 2^{\Act} \setminus \{\emptyset\}$ is a function that defines the set of actions available to each player in each state. We denote $d(a, q)$ as $d_a(q)$.
    \item $\tau: St \times ACT \rightarrow St$ is a deterministic transition function, which assigns a unique successor state $q'= \tau(q, \vec{\alpha})$ to each state $q\in St$ and a joint action $\vec{\alpha} \in ACT$.
    \item $\V: St \times \Props \to \{\top, \bot\}$ ($\Props$ being a set of atomic propositions) is a 2-valued labeling function.
\end{itemize}
\end{definition}

\subsection{Alternating-Time Temporal Logic}\label{sec:atl}
\textbf{Alternating-time Temporal Logic (ATL)} lets us reason about the strategic ability of coalitions of agents over the course of the game. ATL generalises CTL by replacing its path quantifiers $E$ ("there is a path") and $A$ ("for every path") with strategic quantifiers $\langle\langle A \rangle\rangle$. We interpret the formula $\langle\langle A \rangle\rangle\gamma$ as "there exists a collective strategy for a coalition $A$ that allows $A$ to enforce $\gamma$ throughout the game." Additionally, we have temporal operators $X$ ("in the next state"), $G$ ("always from now on"), and $U$ ("until").

Formally, the \textbf{syntax of ATL} is defined as follows:
$$
\phi ::= p \mid \neg \phi \mid \phi \wedge \phi \mid \langle\langle A \rangle\rangle X \phi \mid \langle\langle A \rangle\rangle G \phi \mid \langle\langle A \rangle\rangle (\phi \, U \, \phi),
$$
where $p \in \Props$ is an atomic proposition and $A \subseteq \Agt$ is a subset of all agents.

\subsection{Strategies}\label{sec:strat}
A \textbf{strategy} for an agent $a \in \Agt$ is a set of rules they follow to decide which action to execute in each state. The type of strategy we consider is a perfect-information, memoryless strategy, in which agents have no recall of their previous actions or past states but operate on complete and accurate knowledge of the system.

\begin{definition}[Strategy]\label{def:strategy}
    A \textbf{(memoryless) strategy} for agent $a \in \Agt$ is a function $\sigma_a:St\to \Act$, where $\sigma_a(q) \in d_a(q)$.
\end{definition}

A tuple of strategies for $A \subseteq \Agt$ (one for each agent in $A$) is called a collective strategy for coalition $A$ and is denoted by $\sigma_A$.

\subsection{Paths and Outcomes}\label{sec:paths}
A path is an infinite sequence of states in which each state is obtained from the previous one through a single transition.

\begin{definition}[Path]\label{def:path}
    A \textbf{path} is an infinite sequence $\lambda = q_0 q_1 q_2 \dots$ of states $q_0, q_1, q_2, \dots \in St$ such that for every $i \geq 0$, there exists a joint action $\vec{\alpha_i} \in ACT$ where $\alpha_a^i \in d_a(q_i)$ for all $a \in \Agt$, such that $q_{i+1} = \tau(q_i, \vec{\alpha_i})$.
\end{definition}

We refer to the $i$-th position of a path $\lambda$ by $\lambda[i]$ and to a part of the path between positions $i$ and $j$ as $\lambda[i,j]$.

The outcome of $\sigma_A$ in $q$, or $out(q, \sigma_A)$, is a function that returns a set of all possible paths that can occur as a result of a coalition $A$ executing a strategy $\sigma_A$ from state $q$.

\begin{definition}[Outcome]\label{def:outcome}
    $out(q, \sigma_A) = \{ \lambda = q_0 q_1 q_2 \dots \mid q_0 = q$ and for all $i \ge 0$ there exists a joint action $\vec{\alpha_i} \in ACT$ where $\alpha_a^i \in d_a(q_i)$ for all $a \in \Agt$ and $ \alpha_a^i = \sigma_a(q_i) $ for all $ a \in A$ such that $q_{i+1} = \tau(q_i, \vec{\alpha_i}) \}.$
\end{definition}

\subsection{Semantics of ATL}\label{sec:semantics}
We define the \textbf{semantics of ATL} for a CGM model $M$ and a formula $\phi \in \text{ATL}$ by means of a satisfaction relation $\models$. We write $M, q \models \phi$ to denote that the formula $\phi$ holds in state $q$ of $M$.

The satisfaction relation $\models$ is defined as follows (while the standard Boolean operators ($\top, \bot, \lor, \implies$) are defined as usual):
\begin{itemize}
    \item $M, q \models p \iff \V(q, p) = \top$, for $p \in \Props$,
    \item $M, q \models \neg \phi \iff M, q \not\models \phi$,
    \item $M, q \models \phi_1 \wedge \phi_2 \iff M, q \models \phi_1$ and $M, q \models \phi_2$,
    \item $M, q \models \langle\langle A \rangle\rangle X \phi \iff$ there exists a collective strategy $\sigma_A$ such that $M, \lambda[1] \models \phi$ for every $\lambda \in out(q, \sigma_A)$,
    \item $M, q \models \langle\langle A \rangle\rangle G \phi \iff$ there exists a collective strategy $\sigma_A$ such that $M, \lambda[i] \models \phi$ for every $\lambda \in out(q, \sigma_A)$ and every $i \geq 0$,
    \item $M, q \models \langle\langle A \rangle\rangle \phi_1 \, U \, \phi_2 \iff$ there exists a collective strategy $\sigma_A$ such that for every $\lambda \in out(q, \sigma_A)$ there is some $i \geq 0$ with $M, \lambda[i] \models \phi_2$ and $M, \lambda[j] \models \phi_1$ for all $0 \leq j < i$.
\end{itemize}

Additionally, we define the operator $ F$ ("eventually") as $\langle\langle A \rangle \rangle F\phi := \langle\langle A \rangle\rangle (\top U \phi)$. 

\section{Hierarchical Models}
\label{sec:hcgm}
In this section, we recall the concept of hierarchical representations for CGMs~\cite{Galimullin26hierarchical}.

\subsection{Hierarchical Concurrent Game Models}\label{sec:hcgm-details}

A \textbf{Hierarchical Concurrent Game Model (HCGM)} consists of several modules embedded in one another. Each module has a set of agents and possible actions, which may overlap with other modules. The state space of a module consists of three disjoint sets: $\In$ (input) -- a set of all possible entry points to the module; $\Out$ (output) -- a set of all possible exits from the module; and $St$ -- a set of all other points or internal states in the module.

A box represents an embedded module within the current module. To avoid recursion, a module can embed only a module at a strictly deeper level. We also define $M_1$ as a top-level module, which has no outputs and cannot be embedded in any other module.

A transition function $\tau_i$ is defined such that, for every state in $St_i\cup\In_i\cup$ (the set of outputs of the boxes), and for the full action profiles, the outcome of a transition is always contained in $St_i \cup \Out_i \cup$ (the set of inputs of the boxes).

We formally define an HCGM as follows:

\begin{definition}[HCGM]\label{def:hcgm}
A $\HCGM$ is a tuple of modules $\mathcal{M}=(M_1,...,M_k)$, where $M_i = (\Agt_i, St_i, \In_i, \Out_i, \B_i, \Map_i, \Act_i, d_i, \tau_i, \V_i)$, where:

\begin{itemize}
        \item $\Agt_i = \{a_1^i, \dots, a_{n_i}^i\}$ is a finite nonempty set of active agents.

        \item $St_i = \{q_1^i,...,q_{m_i}^i\}$ is a finite nonempty set of states.

        \item $\In_i$ is a nonempty set of inputs.

        \item $\Out_i$ is a set of outputs. Sets $St_i, \In_i$ and $\Out_i$ are mutually disjoint. Additionally, $\Out_i = \emptyset$ for $i=1$ and $\Out_i \neq \emptyset$ for every other $i$.

        \item $\B_i$ is a finite set of boxes.

        \item $\Map_i:\B_i\to \{i+1,...,k\}$ is a function that maps each box of the current module to a module at least one level deeper. We define $\In(\B_i)$ as a disjoint union $\sqcup_{b\in\B_i} \In_{\Map_i(b)} $ of inputs of all boxes and $\Out(\B_i)$ as a disjoint union $\sqcup_{b\in\B_i} \Out_{\Map_i(b)}$ of outputs of all boxes.

        \item $\Act_i$ is a nonempty set of actions.

        \item $d_i: \Agt_i \times (St_i\cup\In_i\cup\Out(\B_i)) \to 2^{\Act_i} \setminus \{\emptyset\}$ is a function specifying availability of actions at each decision point.

        \item $\tau_i:\{(q,\vec{\alpha})|q\in St_i\cup\In_i\cup\Out(\B_i), \vec{\alpha} \in ACT\}\to St_i \cup \In(\B_i)\cup \Out_i$ is a (total) transition function.

        \item $\V_i: (St_i\cup\In_i\cup\Out(\B_i))\times \Props_i \to \{\top, \bot\}$ ($\Props_i$ being a set of atomic propositions) is a 2-valued labelling function.
\end{itemize}
\end{definition}

Throughout, we assume that the points of distinct modules are pairwise disjoint, so
that every point determines the module it belongs to.

\begin{definition}[Leaf]\label{def:leaf}
    A \textbf{leaf module (leaf) of an HCGM} is a module with no boxes of a deeper level connected to it, that is, for which $\B = \emptyset$.
\end{definition}


\section{Lossless Abstraction for HCGM}
\label{sec:labstraction}
In this section, we introduce a lossless abstraction method for leaf modules of an HCGM. This abstraction simplifies the modules by replacing their internal states with direct transitions from input points ($\In$) to output points ($\Out$) and a single placeholder sink state $end$.

\subsection{Partial Strategies}\label{sec:partstrat}
Let $M = (\Agt, St, \In, \Out, \B, \Map, Act, d, \tau, \V)$ be a concrete leaf module.

\begin{definition}[Partial Strategy]\label{def:partstrat}
    A \textbf{partial (memoryless) strategy} within the leaf $M$ for $a \in \Agt$ is a function $\sigma_a^M:( \In \cup St ) \to Act$, such that $\sigma_a^M(q) \in d_a(q)$ for all $q\in (\In \cup St)$. Analogously, we define a coalitional partial strategy for a coalition of agents $A\subseteq\Agt$ as a tuple of individual partial strategies of all agents in it $\sigma^M_A = \langle\sigma_a^M\rangle_{a\in A}$.
\end{definition}

We denote the set of all partial strategies of agent $a$ within $M$ by $\Sigma^M_a$.

\subsection{Labeled Leaf Module}\label{sec:lossleaf}
A labeled leaf module is a module which has full states of input and output points but only one state $end$. We redefine the transitions in the module by assigning output points and states to pairs of input states and partial grand coalition strategies. Additionally, there is a singular loop transition for $end$. An abstract state $end$ is a representation of all states of the concrete module.

\begin{definition}[Labeled Leaf]\label{def:lossleaf}
    An \textbf{(abstract) labeled leaf} is a tuple $M=(\Agt, St,
    \\\In, \Out, \B, \Map, \Act_\sigma, d_\sigma, \tau_\sigma, \V)$ where:
    \begin{itemize}
        \item $\Agt, \In, \Out, \B$ and $\Map$ are defined as in definition~\ref{def:hcgm}.

        \item $St = \{end\}$, $end$ being a singular placeholder sink state.

        \item $Act_\sigma$ is a set of all actions assigned to all individual partial strategies in $M$. We write $act(\sigma^M)$ as a way of saying "execute strategy $\sigma$". Additionally, $ACT_\sigma$ is a set of joint actions.

        \item $d_\sigma(a)$ for every $a\in \Agt$ is the set of all actions available to $a$ in $M$, that is, all $act(\sigma^M)$ such that $\sigma^M \in \Sigma^M_a$.

        \item $\tau_\sigma: (\In\cup St) \times ACT_\sigma \to (\Out \cup St)$ is a function that assigns to each input point or state and each joint action a state or an output point.

        \item $\mathcal{V} : (\In \cup St\cup \Out) \times \mathcal{PV} \to \{\top, \bot, u\}$ is a 3-valued labeling function.

    \end{itemize}
\end{definition}

\subsection{Lossless Abstraction of a Leaf}\label{sec:lossabstr}

\begin{definition}[Lossless Leaf Abstraction]\label{def:lossleafabst}
    Let $M = (\Agt, St, \In, \Out, \B, \Map,\\ Act, d, \tau, \V)$ be a concrete leaf of an HCGM. The abstract model of $M$ is defined as a labeled leaf of an HCGM $\A(M)= (\A(\Agt), \A(St),
    \A(\In), \A(\Out), \A(\B),\\ \A(\Map), \A(Act), \A(d), \A(\tau), \A(\V))$ where:
    \begin{itemize}
        \item $\A(\Agt) = \Agt$,
        \item $\A(St) = \{end\}$,
        \item $\A(\In) = \In$, $\A(\Out) = \Out$,
        \item $\A(\B) = \B$, $\A(\Map) = \Map$,
        \item $\A(d)(a) = d_\sigma(a)= \{act(\sigma^M)\ |\ \sigma^M \in \Sigma^M_a\}$,
        \item $\A(Act) = Act_\sigma = \bigcup_{a\in\Agt}d_\sigma(a)$, $ACT_\sigma=\prod_{a\in\Agt}d_\sigma(a)$,

        \item $\A(\tau) = \tau_\sigma: (\A(\In)\cup\A(St)) \times ACT_\sigma \to (\A(St)\cup\A(\Out))$, such that $\tau_\sigma(in, act(\sigma^M_\Agt)) = out$ iff there exists some $out$ for which the run from $in$ under the strategy $\sigma^M_\Agt$ reaches $out$ in a finite number of steps. Otherwise $\tau_\sigma(in, act(\sigma^M_\Agt)) = end$. Additionally $\tau_\sigma(end, act(\sigma^M_\Agt)) = end$ for any $act(\sigma^M_\Agt)$.

        \item $ \A(\mathcal{V})(q,p) = \V(q,p)$, for $q\in \A(\In) \cup \A(\Out)$,

        \item         $\A(\V)(end,p) =
            \begin{cases}
                \top    & \text{if } \V(q',p)=\top \text{ for all }q' \in St,\\
                \bot    & \text{if } \V(q',p)=\bot \text{ for all } q' \in St 
            \end{cases}$
    \end{itemize}
    
    If $\A(\V)(end,p)$ cannot be assigned a consistent truth value according to the clause above, then the whole $\A(M)$ is undefined.
\end{definition}

Note that $\tau_\sigma$ is well-defined, since the grand coalition strategy $\sigma^M_\Agt$ fixes every agent's action at every point in $\In \cup St$, and $\tau$ is deterministic.

We formalise the structural and semantic equivalence between the concrete model $\mathcal{M}$ and the abstracted model $\mathcal{A}_i(\mathcal{M})$, where $\A_i(\mathcal{M}) = \A_i(M_1, ..., M_n) =\\(M_1,..., M_{i-1}, \A(M_i), M_{i+1}, ..., M_n)$.

\subsection{Abstract Strategies and Uniformity}\label{sec:uniformity}

To preserve models' behaviour after abstraction, we must restrict the scope of potential strategies. We only consider a (partial) abstract strategy viable if the joint action it executes at each input point of an abstracted module is the same. From now on, when referring to a strategy in the abstract model, we will by default mean a uniform strategy.

\begin{definition}[Uniform strategies]\label{def:uniformity}
A strategy $\sigma_A$ in $\A_i(\mathcal M)$ is \emph{uniform} if
$\sigma_a(in)=\sigma_a(in')$ for all $a\in A$ and all $in,in'\in\In_i$. Accordingly, in the abstract model
$\A_i(\mathcal M)\models\langle\langle A\rangle\rangle\psi$ means that $A$ has a
\emph{uniform} winning strategy.
\end{definition}

\subsection{Proof of Correctness}\label{sec:proof}

\begin{definition}[Corresponding Strategies]\label{def:correspondstrat}

Let $\sigma_A$ be a strategy in $\mathcal M$ and $\sigma^{M_i}_A$ a partial strategy in $M_i$ such that $\sigma^{M_i}_a(q) = \sigma_a(q)$ for every $q \in \In_i \cup St_i$ and $a\in A$.

Then $\sigma_A'$ is a strategy in $\A_i(\mathcal M)$ such that  $\sigma_a(q)=\sigma_a'(q)$ for every $a \in A$ and $q\in  {\mathcal{M}}\setminus (\In_i \cup St_i)$ and for all $q \in \A(\In_i)\cup \A(St_i)$, $\sigma'_a(q) = act(\sigma^{M_i}_a)$.

Analogously, given a strategy $\sigma'_A$ in $\A_i(\mathcal M)$, we have a strategy $\sigma_A$ in $\mathcal M$ such that  $\sigma_a(q)=\sigma_a'(q)$ for every $a \in A$ and $q\in {\mathcal{M}}\setminus (\In_i \cup St_i)$. For all $q \in \In_i \cup St_i$ we have $\sigma_a(q) = \sigma^{M_i}_a(q)$, where $\sigma'_a(in) = act(\sigma^{M_i}_a)$ for all $in \in \In_i$.

\end{definition}

\begin{lemma}[Corresponding Outcomes]\label{lem:outcomes}
Let $sub(\lambda)$ be $\lambda$ with all states of $St_i\cup\ \A(St_i)$ removed.
If $\sigma_A$ and $\sigma'_A$ are corresponding strategies, then

(a) for every $\lambda\in out(\sigma_A)$ there is $\lambda'\in out(\sigma'_A)$
with $sub(\lambda)=sub(\lambda')$, and

(b) for every $\lambda'\in out(\sigma'_A)$ there is $\lambda\in out(\sigma_A)$
with $sub(\lambda)=sub(\lambda')$.
\end{lemma}

\begin{proof}
Outside $M_i$, the two models coincide and $\sigma_A,\sigma'_A$ choose the same actions, so a play can differ only inside a visit to $M_i$. From correspondence, we have $\sigma'_A(in) = act(\sigma^{M_i}_A)$ and $\sigma_A|M_i=\sigma^{M_i}_A$.

Let us take a path $\lambda\in out(\sigma_A)$ that visits $M_i$ once by $in$ and exits by $out$. Then there is some $\lambda'\in out(\sigma'_A)$ that visits $M_i$ by entering it in $in$. Additionally by Definition~\ref{def:lossleafabst}, there has to exist an extension $\sigma_\Agt$ of $\sigma_A$ for which $\tau_\sigma(in,\sigma^M_\Agt)=out$.

Similar logic can be applied to the case when $\lambda$ visits $M_i$ through $in$ but never exits, in which case there has to exist an abstract transition from $in$ to $end$.

While this argument only accounts for a path with a single visit to $M_i$, it extends easily to multiple visits by considering the first visit and continuing iteratively.

The opposite case is even more straightforward, as taking some path $\lambda'\in out(\sigma'_A)$ that visits a module $M_i$ once, by entering it in $in$ and exiting in $out$, means there exists a strategy corresponding to the action $act(\sigma^{M_i}_A) = \sigma_A'(in)$ such that the visit to $M_i$ starting in $in$ has to end in $out$, and for which by definition $\sigma_A|M_i=\sigma^{M_i}_A$.
\end{proof}

\begin{theorem}\label{thm:F}
    Let $M_i$ be a leaf such that $\forall q\in St_{i}\cup\A(St_i)\  q \not\models\phi$. Then, $\A_i(\mathcal{M})$ is defined and
    $$
    \A_i(\mathcal{M}), q_0 \models \langle\langle A\rangle\rangle F\phi \iff \mathcal{M},q_0\models \langle\langle A\rangle\rangle F\phi,
    $$

    where $q_0$ is an input point of $M_1$.
\end{theorem}

\begin{proof}
$\mathcal{M}, q_0\models \langle\langle A\rangle\rangle F\phi \implies \A_i(\mathcal{M}),q_0\models \langle\langle A\rangle\rangle F\phi$.

Let's consider a winning strategy $\sigma_A$ in $\mathcal{M}$ and its corresponding strategy in $\A_i(\mathcal{M})$. Then based on Lemma~\ref{lem:outcomes} for every $\lambda'\in out(\sigma'_A)$ there exists a $\lambda\in out(\sigma_A)$ such that $sub(\lambda)=sub(\lambda')$. Because we know that there is a $q\in\lambda$ that is not in $St_i \cup \A(St_i)$ and for which $q\models\phi$, we know that $q\in sub(\lambda)$ and therefore $q\in sub(\lambda')$. Thus $\lambda' \models F\phi$.

The proof of the opposite implication is analogous.
\end{proof}

\begin{theorem}\label{thm:G}
    Let $M_i$ be a leaf such that $\forall q\in St_{i}\cup\A(St_i)\  q \models\phi$. Then, $\A_i(\mathcal{M})$ is defined and
    $$
    \A_i(\mathcal{M}), q_0\models \langle\langle A\rangle\rangle G\phi \iff \mathcal{M}, q_0\models \langle\langle A\rangle\rangle G\phi,
    $$
    where $q_0$ is an input point of $M_1$.
\end{theorem}

\begin{proof}
$\mathcal{M}, q_0\models \langle\langle A\rangle\rangle G\phi \implies \A_i(\mathcal{M}), q_0\models \langle\langle A\rangle\rangle G\phi$.

Let's consider a winning strategy $\sigma_A$ in $\mathcal{M}$ and its corresponding strategy in $\A_i(\mathcal{M})$. Then based on Lemma~\ref{lem:outcomes} for every $\lambda'\in out(\sigma'_A)$ there exists a $\lambda\in out(\sigma_A)$ such that $sub(\lambda)=sub(\lambda')$. Because $q\models\phi$ for all $q\in sub(\lambda)\cup\A(St_i)$ we can say that for all $q'\in \lambda'$, $q'\models\phi$. Thus $\lambda'\models G\phi$.

The proof of the opposite implication is analogous.
\end{proof}

\subsection{Example}\label{sec:example}

\begin{figure}[t]
\centering
\begin{tikzpicture}[>=stealth, font=\small,
    pt/.style={circle, draw, fill=white, minimum size=7mm, inner sep=1pt, font=\scriptsize},
    inpt/.style={pt},
    outpt/.style={pt},
    intpt/.style={pt},
    endpt/.style={pt, dashed},
    mod/.style={draw, thick, rounded corners=3pt},
    lbl/.style={font=\scriptsize, fill=white, inner sep=1pt}]
  \draw[mod] (0,-0.8) rectangle (4,2.6);
  \node[lbl, anchor=south west] at (0,2.65) {(a) concrete leaf $M$ };
  \node[inpt]  (i1) at (0,1.9)   {$in_1$};
  \node[inpt]  (i2) at (0,0.7)   {$in_2$};
  \node[intpt] (q1) at (1.4,1.9) {$q_1$};
  \node[intpt] (q2) at (2.6,1.9) {$q_2$};
  \node[intpt] (q3) at (2.0,0.7) {$q_3$};
  \node[outpt] (o1) at (4,1.9)   {$out_1$};
  \node[outpt] (o2) at (4,0.7)   {$out_2$};
  \draw[->] (i1) -- (q1);
  \draw[->] (q1) -- (q2);
  \draw[->] (q2) -- (o1);
  \draw[->] (i2) -- (q3);
  \draw[->] (q3) -- node[lbl, above] {$\langle\alpha,\alpha\rangle$} (o2);
  \draw[->] (q3) -- node[lbl, left] {$\langle\alpha,\beta\rangle$} (q2);
  \draw[->] (q3) to[loop below] node[lbl, below] {$\langle\beta,\cdot\rangle$} (q3);
  \node[lbl, anchor=west] at (0.1,-0.5) {$\prop{p}$: $out_1$};
  \draw[mod] (6,-0.8) rectangle (10,2.6);
  \node[lbl, anchor=south west] at (6,2.65) {(b) abstract leaf $\A(M)$ };
  \node[inpt]  (ai1)  at (6,1.9)   {$in_1$};
  \node[inpt]  (ai2)  at (6,0.7)   {$in_2$};
  \node[endpt] (aend) at (8,0.1)  {$end$};
  \node[outpt] (ao1)  at (10,1.9)  {$out_1$};
  \node[outpt] (ao2)  at (10,0.7)  {$out_2$};
  \draw[->] (ai1) -- node[lbl, above] {$\langle\ \cdot\ \rangle$} (ao1);
  \draw[->] (ai2) -- node[lbl, sloped, above] {$\langle\sigma^1_a,\sigma^2_b\rangle$} (ao1);
  \draw[->] (ai2) -- node[lbl, above, pos=0.6] {$\langle\sigma^1_a,\sigma^1_b\rangle$} (ao2);
  \draw[->] (ai2) -- node[lbl, sloped, below] {$\langle\sigma^2_a,\cdot\rangle$} (aend);
  \draw[->] (aend) to[loop below] node[lbl, below] {} (aend);
  \node[lbl, anchor=west] at (8.6,0.1) {$\prop{p}\mapsto\bot$};
\end{tikzpicture}

\caption{The example leaf $M$ (left) and its abstraction $\A(M)$ (right). Unlabeled transitions in $M$ have been assigned a default tuple of actions $\langle\alpha,\alpha \rangle$ and are forced. The abstract actions $act(\sigma)$ are written as $\sigma$, and $\cdot$ is any available action. The placeholder state $end$ is reachable if $a$ plays $\beta$ at $q_3$ in which case the run never leaves $M$.}
\label{fig:example}
\end{figure}
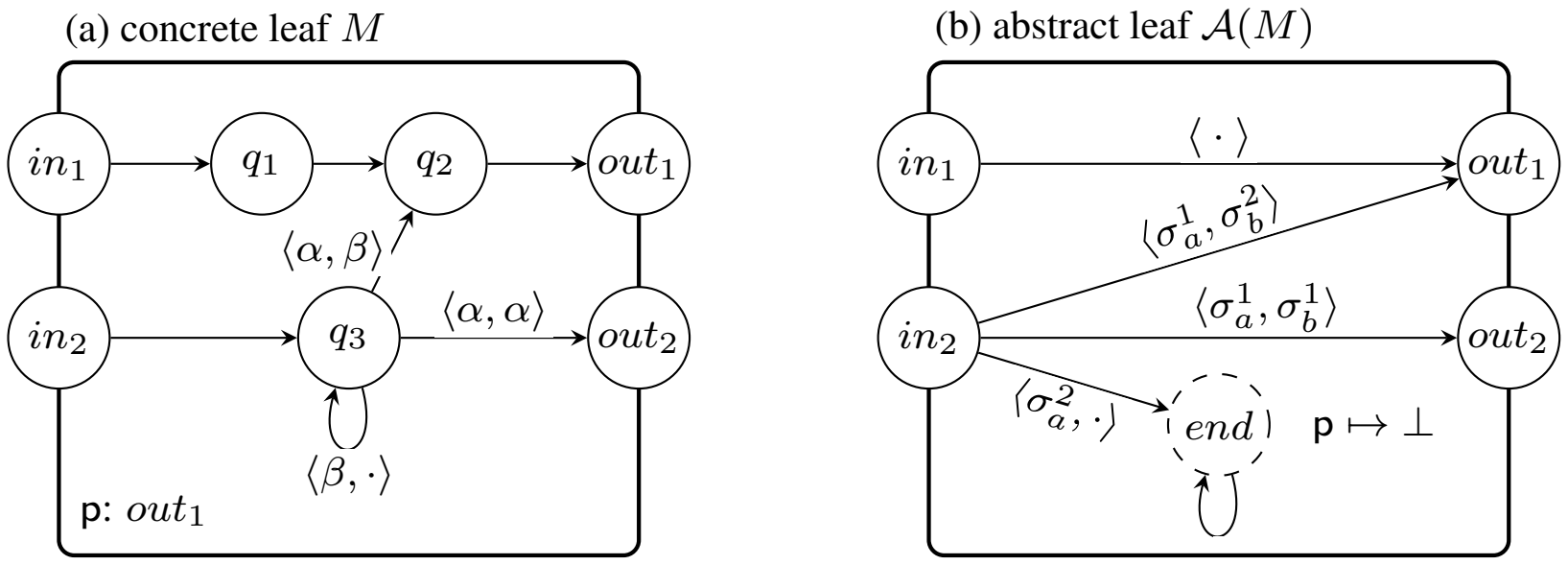

\paragraph{Specification.}
Let $M=\langle\Agt, St, \In, \Out, \B, \Map, Act, d, \tau, \V\rangle$ be the leaf module depicted in Figure~\ref{fig:example}.(a), where:
\begin{itemize}
    \item $\Agt = \{a, b\}$, $\In = \{in_1, in_2\}$, $St = \{q_1, q_2, q_3\}$, $\Out = \{out_1, out_2\}$, and $\B=\emptyset$,
    \item $Act = \{\alpha, \beta\}$. We write joint actions as $\langle\alpha_a, \alpha_b\rangle$, where the first component is the action of $a$ and the second the action of $b$,

    \item $d_a(q)=d_b(q)=\{\alpha\}$ for every $q\in(\In\cup St)\setminus\{q_3\}$ and $d_a(q_3)=d_b(q_3)=\{\alpha, \beta\}$. Because at points in $\In\cup St \setminus\{q_3\}$ all agents have only one available action, all transitions from them are fixed.

    \item $\tau(in_1,\langle\ \cdot\ \rangle)=q_1$, $\tau(in_2,\langle\ \cdot\ \rangle)=q_3$, $\tau(q_1,\langle\ \cdot\ \rangle)=q_2$, $\tau(q_2,\langle\ \cdot\ \rangle)=out_1$,
    $\tau(q_3,\langle\alpha,\alpha\rangle)=out_2$, $\tau(q_3,\langle\alpha,\beta\rangle)=q_2$, $\tau(q_3,\langle\beta,\cdot\rangle)=q_3$, where $\cdot$ is any action,
    \item $\Props = \{\prop{p}\}$, where $\prop{p}$ holds only in $out_1$.
\end{itemize}

\paragraph{Partial strategies and abstract actions.}
By Definition~\ref{def:partstrat}, a partial strategy assigns one available action to each point of $\In \cup St$. Because agents have a choice only at $q_3$, each of them has exactly two partial strategies, and we have for $x\in\{a,b\}$, $\sigma^1_x$ plays $\alpha$ at $q_3$ and $\sigma^2_x$ plays $\beta$ at $q_3$. Hence $\Sigma^M_a=\{\sigma^1_a,\sigma^2_a\}$ and $\Sigma^M_b=\{\sigma^1_b,\sigma^2_b\}$.
By Definition~\ref{def:lossleafabst} in the abstract leaf we create an action for every partial strategy, and so $d_\sigma(x)=\{act(\sigma^1_x), act(\sigma^2_x)\}$ is a set of available actions for $x\in\{a,b\}$, and $ACT_\sigma=d_\sigma(a)\times d_\sigma(b)$ is a set of joint actions one corresponding to each tuple of strategies $\langle\sigma^j_a,\sigma^k_b\rangle$ where $j,k\in\{1,2\}$. For $\langle act(\sigma^j_a),act(\sigma^k_b)\rangle$ we write $act(\langle\sigma^j_a,\sigma^k_b\rangle)$.

\paragraph{Abstract transition function.}
To determine the value of $\tau_\sigma(in,act(\langle\sigma^j_a,\sigma^k_b\rangle))$ we look at the unique run in $M$ from $in$ under $\langle\sigma^j_a,\sigma^k_b\rangle$. From $in_1$ the run is fixed, so $\tau_\sigma(in_1,\cdot)=out_1$ for all joint actions. From point $in_2$ for strategies $\langle\sigma^1_a,\sigma^1_b\rangle$, $\langle\sigma^1_a,\sigma^2_b\rangle$ the run exits the leaf through respectively $out_2$ and $out_1$. If the strategy $\langle\sigma^2_a,\sigma^k_b\rangle$, $k\in\{1,2\}$ is played from $in_2$ then the run stays in $q_3$ and never reaches any output.

The resulting abstract leaf $\A(M)$ is depicted in Figure~\ref{fig:example}.(b).

\begin{remark}
The example portrays a trade-off behind the construction. While we reduce the number of points in the module by removing its states, the number of abstract actions of an agent equals the number of its partial strategies, which can be large when an agent has many choices inside the leaf.
\end{remark}

\paragraph{Valuation of propositions.}
Since $\prop{p}$ is false in all of $q_1, q_2, q_3$, by Definition~\ref{def:lossleafabst} we have $\A(\V)(end,\prop{p})=\bot$. All input and output points retain their original valuations of all propositions.

\paragraph{Applying the theorems.}
We illustrate Theorem~\ref{thm:F} and Theorem~\ref{thm:G} on $M$ and $\A(M)$. Because $\prop{p}$ only holds in $out_1$ and $\A(\V)(end,\prop{p})=\bot$, we have $q \not\models \prop{p}$ for all $q \in St \cup \A(St) = \{q_1, q_2, q_3, end\}$. Thus, the preconditions of Theorem~\ref{thm:F} for $\phi = \prop{p}$ and Theorem~\ref{thm:G} for $\phi = \neg\prop{p}$ are satisfied.

Let us consider the formula $\langle\langle a\rangle\rangle F\prop{p}$. If the run visits point $in_1$, then in $M$, every agent has only action $\alpha$ available along $in_1, q_1, q_2$, so every path from $in_1$ follows $in_1 \to q_1 \to q_2 \to out_1$. In $\A(M)$ we have $\tau_\sigma(in_1,\cdot)=out_1$ for all joint actions. Since $out_1 \models \prop{p}$, both $M, in_1 \models \langle\langle a\rangle\rangle F\prop{p}$ and $\A(M), in_1 \models \langle\langle a\rangle\rangle F\prop{p}$ hold.

If the run visits $in_2$, in $M$ the first transition is always to $q_3$. Then, if $a$ plays $\beta$ at $q_3$, the run loops in $q_3$ and if $a$ plays $\alpha$, agent $b$ can respond with $\alpha$ to transition to $out_2$, avoiding $out_1$. In $\A(M)$, if $a$ chooses $act(\sigma^2_a)$, the transition leads to the sink $end$ regardless of $b$'s action and if $a$ chooses $act(\sigma^1_a)$, agent $b$ can play $act(\sigma^1_b)$ to reach $out_2$. Hence, $M, in_2 \not\models \langle\langle a\rangle\rangle F\prop{p}$ and $\A(M), in_2 \not\models \langle\langle a\rangle\rangle F\prop{p}$.

Symmetrically, by Theorem~\ref{thm:G}, the formula $\langle\langle a\rangle\rangle G\neg\prop{p}$ fails at $in_1$ in both models (since $out_1$ is always reached) and holds at $in_2$ in both models, where $a$ enforces $\neg\prop{p}$ indefinitely by playing $\sigma^2_a$ in $M$ and $act(\sigma^2_a)$ in $\A(M)$.

\begin{remark}
Note that for simplicity, the example evaluates formulas strictly within one leaf and considers only a single visit to it, so the uniformity or what happens outside the module is not considered. In a full HCGM, the leaf can be visited several times, through different inputs, and the chosen strategy must be uniform.
\end{remark} 

\section{Conclusions and Future Work}
\label{sec:conclusions}
In this report, we introduced a possible way of reducing the state-space of HCGMs. We define a lossless abstraction method that replaces internal states with a single abstract state, while preserving input and output points ($\In$ and $\Out$), so it does not affect the rest of the global model. We prove that, under uniform strategies, corresponding strategies produce equivalent outcomes (Lemma~\ref{lem:outcomes}), ensuring the preservation of reachability and safety properties for the $F$ and $G$ modalities (Theorems~\ref{thm:F} and~\ref{thm:G}).

We also discuss limitations of the presented method, such as the explosion of the action space due to abstract actions corresponding to agents' partial strategies. Additionally, we have applied abstraction only to leaf modules, without inner-module extension or experimental implementation in model checkers such as STV. This abstraction provides a mathematical foundation for further exploration, such as developing a 3-valued, coalition-labeled abstraction where the coalition's strategic ability determines the assignment of \emph{must} and \emph{may} transitions within the module. Another possible direction is to extend the framework beyond leaf models and apply it recursively to inner modules. Those extensions, together with providing experimental evaluation, remain subjects of future work.

\bibliographystyle{plain}
\bibliography{wojtek,wojtek-own}

\end{document}